\documentclass[sigconf,nonacm]{acmart}

\usepackage{graphicx}
\usepackage{listings}
\usepackage{tikz}
\usetikzlibrary{arrows.meta,positioning,fit}
\AtBeginDocument{%
  }

\begin{document}

\title{Multi-GPU Acceleration of Large-Scale T-Count Optimization}

\author{Kento Ueda}
\email{Kento.Ueda@ibm.com}
\affiliation{%
  \institution{IBM Quantum}
  \city{Cambridge}
  \country{USA}
}

\author{Jun Doi}
\email{DOICHAN@jp.ibm.com}
\affiliation{%
  \institution{IBM Quantum}
  \city{Tokyo}
  \country{Japan}
}

\begin{abstract}
Algebraic T-count optimization can itself become a substantial classical workload for large fault-tolerant quantum circuits. Third-order homogeneous polynomial elimination (TOHPE), for example, repeatedly constructs and reduces a binary constraint matrix and aggregates transformations generated from a quadratic number of parity-table column pairs. We present a distributed multi-GPU implementation of TOHPE that handles these two workloads separately. The constraint matrix is constructed directly in a block-cyclic GPU layout, and the $\mathrm{GF}(2)$ nullspace solver combines chunk-wise forward elimination with batched, bit-packed collectives for reduced-row-echelon-form generation. Candidate selection avoids materializing candidate vectors: it regenerates them from column indices, assigns equivalent vectors to the same hash-owned subset, and bounds memory use by processing subsets independently.

We evaluate the implementation on an NVIDIA GB200 NVL72 system using a $\mathrm{GF}(2^{256})$ multiplier whose initial parity table contains 458752 columns. Because changing the GPU count changes the sequence of TOHPE updates, we compare per-iteration timings over the 117 iterations shared by all configurations. Scaling from 4 to 16 GPUs reduces the mean iteration time from 84.45~s to 35.80~s, a 2.36$\times$ speedup; the nullspace solver and candidate-selection kernel achieve 2.56$\times$ and 1.78$\times$ speedups, respectively. The measurements also expose two limits. In forward elimination each GPU still receives roughly the entire constraint matrix, and candidate selection replicates the quadratic pair scan on every GPU.
Thus, distribution makes this large instance tractable while identifying the communication and redundant computation that must be removed for further scaling.

\end{abstract}


\maketitle

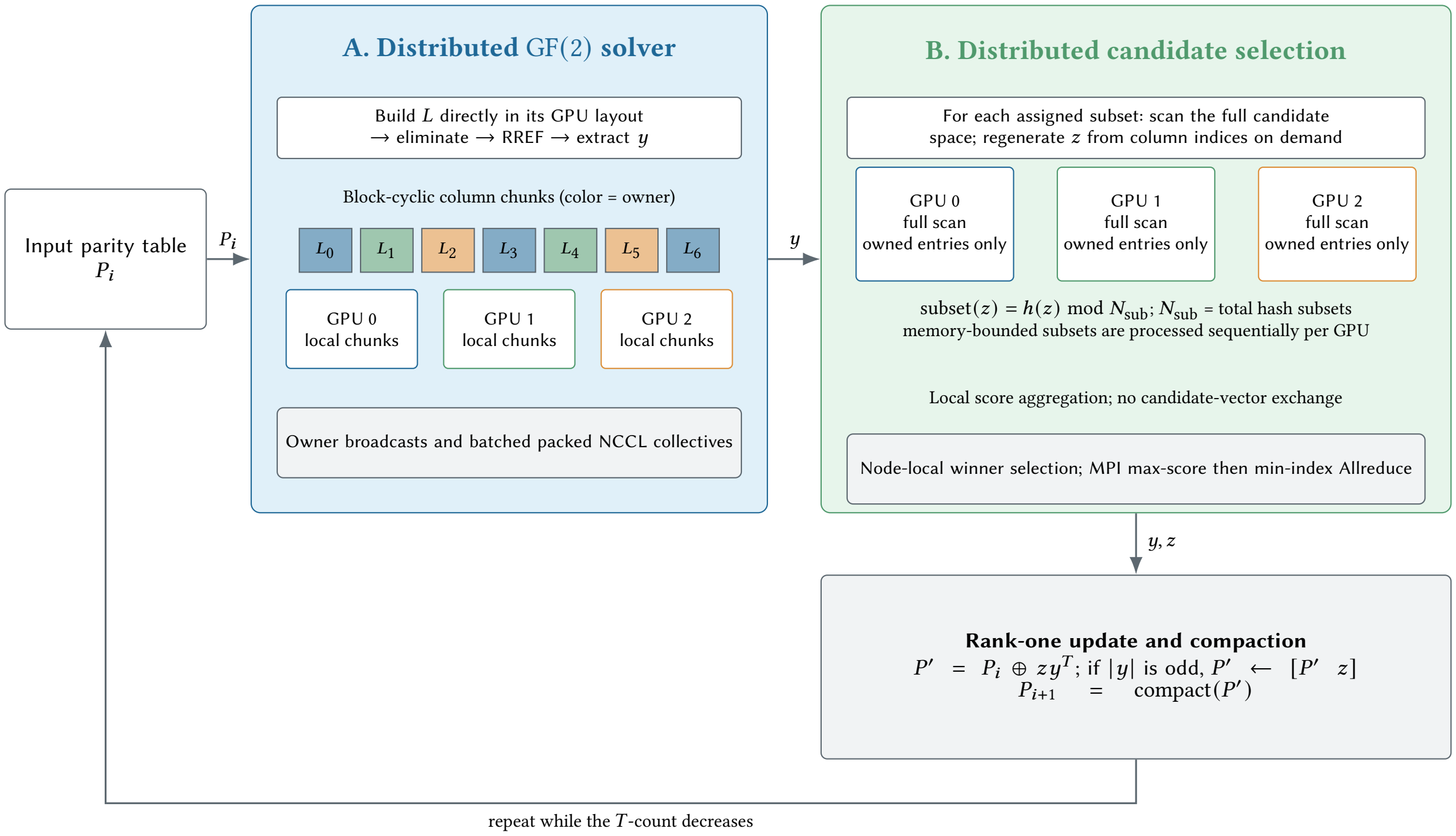
\begin{figure*}[!t]
\centering
\definecolor{tohpeblue}{RGB}{31,104,151}
\definecolor{tohpebluefill}{RGB}{224,240,249}
\definecolor{tohpegray}{RGB}{93,104,112}
\definecolor{tohpegrayfill}{RGB}{241,243,244}
\definecolor{tohpegreen}{RGB}{80,154,109}
\definecolor{tohpegreenfill}{RGB}{231,245,235}
\definecolor{tohpeorange}{RGB}{220,143,57}

\begin{tikzpicture}[
  font=\sffamily\footnotesize,
  >={Latex},
  flow/.style={->, semithick, draw=tohpegray},
  io/.style={
    draw=tohpegray,
    rounded corners=2pt,
    fill=white,
    minimum width=23mm,
    minimum height=16mm,
    text width=21mm,
    align=center,
    inner sep=2pt
  },
  solverpanel/.style={
    draw=tohpeblue,
    rounded corners=3pt,
    fill=tohpebluefill,
    minimum width=59mm,
    minimum height=58mm
  },
  candidatepanel/.style={
    draw=tohpegreen,
    rounded corners=3pt,
    fill=tohpegreenfill,
    minimum width=72mm,
    minimum height=58mm
  },
  stagebox/.style={
    draw=tohpegray,
    rounded corners=1.5pt,
    fill=white,
    minimum height=7mm,
    align=center,
    inner sep=1.5pt,
    font=\sffamily\scriptsize
  },
  gpu/.style={
    draw=tohpegray,
    rounded corners=1.5pt,
    fill=white,
    minimum width=15mm,
    minimum height=9mm,
    align=center,
    inner sep=1pt,
    font=\sffamily\scriptsize
  },
  collective/.style={
    draw=tohpegray,
    rounded corners=2pt,
    fill=tohpegrayfill,
    minimum height=8mm,
    align=center,
    inner sep=1.5pt,
    font=\sffamily\scriptsize
  },
  update/.style={
    draw=tohpegray,
    rounded corners=2pt,
    fill=tohpegrayfill,
    minimum width=72mm,
    minimum height=21mm,
    text width=67mm,
    align=center,
    inner sep=2pt
  }
]

\node[io] (input) {Input parity table\\$P_i$};
\node[solverpanel, right=5mm of input] (solver) {};
\node[candidatepanel, right=6mm of solver] (candidate) {};

\node[font=\bfseries, text=tohpeblue]
  at ([yshift=24mm]solver.center)
  {A. Distributed $\mathrm{GF}(2)$ solver};
\node[stagebox, text width=52mm]
  at ([yshift=15mm]solver.center)
  {Build $L$ directly in its GPU layout $\rightarrow$ eliminate
   $\rightarrow$ RREF $\rightarrow$ extract $y$};
\node[font=\scriptsize]
  at ([yshift=7mm]solver.center) {Block-cyclic column chunks (color = owner)};
\foreach \i/\dx/\c in {
  0/-21/tohpeblue,1/-14/tohpegreen,2/-7/tohpeorange,
  3/0/tohpeblue,4/7/tohpegreen,5/14/tohpeorange,6/21/tohpeblue}
  \node[draw=tohpegray, fill=\c!55, minimum width=6mm,
    minimum height=5mm, inner sep=0pt, font=\tiny]
    at ([xshift=\dx mm,yshift=1mm]solver.center) {$L_{\i}$};
\node[gpu, draw=tohpeblue]
  (sg0) at ([xshift=-18mm,yshift=-8mm]solver.center) {GPU 0\\local chunks};
\node[gpu, draw=tohpegreen]
  (sg1) at ([yshift=-8mm]solver.center) {GPU 1\\local chunks};
\node[gpu, draw=tohpeorange]
  (sg2) at ([xshift=18mm,yshift=-8mm]solver.center) {GPU 2\\local chunks};
\node[collective, text width=52mm]
  at ([yshift=-21mm]solver.center)
  {Owner broadcasts and batched packed NCCL collectives};

\node[font=\bfseries, text=tohpegreen]
  at ([yshift=24mm]candidate.center)
  {B. Distributed candidate selection};
\node[stagebox, text width=65mm]
  at ([yshift=15mm]candidate.center)
  {For each assigned subset: scan the full candidate space;
   regenerate $z$ from column indices on demand};
\node[gpu, draw=tohpeblue, minimum width=18mm, minimum height=13mm]
  (cg0) at ([xshift=-23mm,yshift=4mm]candidate.center)
  {GPU 0\\full scan\\owned entries only};
\node[gpu, draw=tohpegreen, minimum width=18mm, minimum height=13mm]
  (cg1) at ([yshift=4mm]candidate.center)
  {GPU 1\\full scan\\owned entries only};
\node[gpu, draw=tohpeorange, minimum width=18mm, minimum height=13mm]
  (cg2) at ([xshift=23mm,yshift=4mm]candidate.center)
  {GPU 2\\full scan\\owned entries only};
\node[font=\scriptsize, align=center]
  at ([yshift=-7mm]candidate.center)
  {$\operatorname{subset}(z)=h(z)\bmod N_{\mathrm{sub}}$;
   $N_{\mathrm{sub}}$ = total hash subsets\\
   memory-bounded subsets are processed sequentially per GPU};
\node[font=\scriptsize, align=center]
  at ([yshift=-16mm]candidate.center)
  {Local score aggregation; no candidate-vector exchange};
\node[collective, text width=65mm]
  at ([yshift=-24mm]candidate.center)
  {Node-local winner selection; MPI max-score then min-index Allreduce};

\node[update, below=7mm of candidate] (updatebox) {
  \textbf{Rank-one update and compaction}\\
  $P'=P_i\oplus zy^T$; if $|y|$ is odd, $P'\leftarrow[P'\;z]$\\[-1pt]
  $P_{i+1}=\operatorname{compact}(P')$
};

\draw[flow] (input) -- node[above, font=\scriptsize] {$P_i$} (solver);
\draw[flow] (solver) -- node[above, font=\scriptsize] {$y$} (candidate);
\draw[flow] (candidate.south) --
  node[right, font=\scriptsize] {$y,z$} (updatebox.north);
\draw[flow]
  (updatebox.south) -- ++(0,-5mm)
  -| node[pos=0.25, below, font=\scriptsize] {repeat while the $T$-count decreases}
  (input.south);

\end{tikzpicture}

\caption{
Overview of one distributed GPU TOHPE iteration.  The $\mathrm{GF}(2)$ solver
partitions matrix data and communicates packed elimination data.  Candidate
selection instead partitions ownership by hash, rescans the full pair space
for every subset, and regenerates candidate vectors on demand.  Candidate
vectors are not exchanged; only the winning score and index are reduced across
MPI processes.  The contrast exposes communication and replicated enumeration
as the respective scaling limits.
}
\Description{A TOHPE iteration with two sequential GPU phases.  The distributed
GF(2) solver stores block-cyclic matrix chunks and uses NCCL collectives.  The
candidate-selection phase assigns memory-bounded hash subsets to GPUs; each
subset scans all column pairs, regenerates candidates from column indices,
aggregates scores locally without exchanging candidate vectors, and participates
in a final score-and-index reduction.  The selected y and z define a rank-one
update, an odd-weight correction when required, and compaction.}
\label{fig:tohpe-gpu-overview}

\end{figure*}

\section{Introduction}
In fault-tolerant quantum computing, non-Clifford operations require more substantial cost to implement than Clifford operations in many proposed architectures~\cite{bravyi2005universal,fowler2009high,beverland2021cost}. In particular, implementing a T gate in a Clifford+T circuit typically requires the preparation and consumption of a magic state~\cite{bravyi2005universal,campbell2017roads,fowler2012surface,litinski2019game}.
The T-count is an important resource metric for fault-tolerant computing architectures, especially when magic-state preparation constitutes a significant resource overhead~\cite{bravyi2016improved,bravyi2016trading,howard2017application}. Consequently reducing the number of T gates can reduce the resources required for fault-tolerant quantum computation, motivating a broad range of T-count optimization techniques~\cite{amy2014polynomial,amy2019t,heyfron2019efficient,kissinger2020reducing}.

Existing optimizers span different points in the tradeoff between optimization strength and classical compilation cost. Algebraic methods for Hadamard-free circuits over ($\{\mathrm{CNOT},S,T\}$) represent the non-Clifford action using phase polynomials, weighted polynomials, signature tensors, and binary gate-synthesis or parity matrices~\cite{amy2019t,heyfron2019efficient,vandaele2025lower}. Heyfron and Campbell proposed TODD, which reduces the number of columns in a gate-synthesis matrix while preserving the corresponding signature tensor~\cite{heyfron2019efficient}. More recently, Vandaele proposed TOHPE, a lower-complexity algorithm based on rank-one transformations of parity tables, together with FastTODD, which improves the computational complexity and reduction performance of the original TODD procedure~\cite{vandaele2025lower}. Graphical approaches based on the ZX calculus provide another family of T-count optimization techniques~\cite{kissinger2020reducing,de2019techniques}. Recent lightweight phase-folding methods can process very large circuits with near-linear classical cost, demonstrating that large quantum circuits do not require large-scale classical resources for T-count optimization~\cite{albarghouthi2026tzap}.
Our focus is instead on the more computationally intensive regime of algebraic optimization.

We study TOHPE as a representative workload from this regime. For an ($n\times m$) parity table, TOHPE repeatedly solves a binary linear system and evaluates transformations derived from pairs of parity-table columns~\cite{vandaele2025lower}. Its two dominant kernels have fundamentally different computational structures: a bit-packed linear-algebra workload over ($\mathrm{GF}(2)$) and a workload over ($O(m^2)$) column pairs. A single TOHPE invocation has overall complexity
\(O(n^2m^3)\)~\cite{vandaele2025lower}, making both computation and memory consumption bottleneck for large parity tables. These two kernels expose different forms of parallelism. The linear-algebra kernel has a shrinking triangular structure and requires communication after pivot selection. In contrast candidate processing exposes many independent column-pair computations, however, their results must be reduced by candidate value. The sizes and costs of these workloads change from one iteration to the next because every TOHPE transformation modifies the parity table.

We investigate a distributed multi-GPU implementation tailored to these distinct workloads.\footnote{The implementation is available at \url{https://github.com/to24toro/tohpe_gpu}.} The ($\mathrm{GF}(2)$) kernel uses a column-wise block-cyclic layout and batched bit-packed collectives, while candidate aggregation uses hash-based ownership and regenerates candidate vectors on demand to reduce storage. On an NVIDIA GB200 system, we evaluate the scaling behavior and show that the two kernels exhibit different limits: forward elimination is constrained by communication granularity, whereas candidate aggregation is limited by replicated pair enumeration. In addition, we observe that their relative costs evolve during optimization as the parity table and linear systems change.

\section{Background and Problem Definition}
\label{sec:background}

TOHPE~\cite{vandaele2025lower} optimizes the \(T\)-count of Hadamard-free Clifford+\(T\) circuits. General Clifford+\(T\) circuits can be handled by Hadamard gadgetization or circuit partitioning. We use Hadamard gadgetization in this work. The non-Clifford phase is represented by a binary parity table
\begin{equation}
P=
\begin{bmatrix}
p_1 & p_2 & \cdots & p_m
\end{bmatrix}
\in\mathbb{F}_2^{n\times m},
\end{equation}
where each column corresponds to a \(T\)-type parity term, so \(m\) is the represented \(T\)-count. TOHPE reduces the number of columns by applying rank-one updates
\begin{equation}
P' = P \oplus z y^T,
\qquad
z\in\mathbb{F}_2^n,\quad
y\in\mathbb{F}_2^m.
\label{eq:rank-one-update}
\end{equation}
The algebraic conditions under which this update preserves the represented phase are summarized in Appendix~\ref{app:tohpe-details}.

To obtain \(y\), TOHPE constructs a binary constraint matrix from pairs of rows of \(P\),
\begin{equation}
L_{(\alpha,\beta),:}
=
P_{\alpha}\wedge P_{\beta},
\qquad
0\leq\alpha\leq\beta<n,
\label{eq:constraint-matrix}
\end{equation}
and solves
\begin{equation}
Ly=0.
\end{equation}
The matrix \(L\) has \(m\) columns and at most \(n(n+1)/2\) rows. Each iteration therefore involves constructing \(L\), reducing it over \(\mathbb{F}_2\), and extracting a suitable nullspace vector.

For a selected \(y\), TOHPE searches for \(z\) among the columns of \(P\) and their pairwise XORs,
\begin{equation}
Z=
\left\{
P_{:,i}\oplus P_{:,j}
\mid 0\leq i<j<m
\right\}
\cup
\left\{
P_{:,i}
\mid 0\leq i<m
\right\}.
\label{eq:z-candidates}
\end{equation}
There are \(m(m-1)/2\) column pairs. Different pairs can produce the same \(z\), so their contributions must be combined before selecting the best update. The selected transformation is applied to \(P\), zero and duplicate columns are removed, and the process repeats. The scoring rule and the remaining algebraic details are given in Appendix~\ref{app:tohpe-details}.

The computation is dominated by two kernels: the nullspace computation over \(\mathbb{F}_2\) and the \(O(m^2)\) search over column pairs. They have different parallel structures. Elimination proceeds through a shrinking pivot-dependent matrix, while candidate evaluation consists of many independent pair computations followed by aggregation of equal \(z\). Both workloads also change as the parity table is reduced from one TOHPE iteration to the next.

Figure~\ref{fig:tohpe-gpu-overview} shows where the distributed GPU
implementation enters one TOHPE iteration.  The accelerator covers the three
data-intensive phases: construction of the constraint matrix, solution of the
binary nullspace problem, and selection of the best \(z\) candidate.  The
resulting \(y\) and \(z\) define the rank-one update, after which the reduced
parity table is fed to the next iteration.

\section{Distributed GPU TOHPE}
Figure~\ref{fig:tohpe-gpu-overview} shows the execution flow of a TOHPE iteration and its distributed GPU implementation. Given the current parity table $P$, each iteration consists of four stages: (1) constructing the constraint matrix $L$, (2) finding an admissible nullspace vector $y$, (3) selecting an update vector $z$, and (4) applying the rank-one update and removing redundant columns.

The first three stages are GPU-accelerated. We use distributed GF(2) linear algebra with a block-cyclic data layout and NCCL collectives to construct $L$ and compute its nullspace. For selecting $z$, hash-based candidate ownership allows contributions from column pairs to be aggregated without storing full candidate vectors. The resulting update is then applied to the parity table, which serves as the input to the next iteration.
Our implementation builds upon the implementation of TOHPE provided by Vandaele ~\cite{vandaele2025lower}. We use it as a reference for the underlying algorithm and develop GPU-specific implementations of the computationally intensive stages.

We next describe the distributed nullspace computation and candidate selection in detail.
\subsection{Distribution of nullspace solver}
\label{subsec:nullspace}
The first two GPU-accelerated stages in Fig.~\ref{fig:tohpe-gpu-overview} construct the constraint matrix $L$ and find an admissible nullspace vector $y$ satisfying $Ly=0$.
At iteration $i$, the current parity table $P\in\mathbb{F}_2^{n\times m_i}$ defines a constraint matrix with at most $n(n+1)/2$ rows and $m_i$ columns. After removing all-zero rows, we reduce $L$ to reduced row-echelon form (RREF) and extract a suitable nullspace vector.
The number of constraint rows grows quadratically with $n$, making single-GPU storage and computation increasingly expensive. We therefore distribute the constraint matrix and its associated operations across multiple GPUs.
Each GPU is controlled by a dedicated host thread. Communication is performed using NCCL collectives across $G=N_{\mathrm{dev}}N_{\mathrm{proc}}$ GPUs, where $N_{\mathrm{dev}}$ is the number of GPUs per MPI process and $N_{\mathrm{proc}}$ is the number of MPI processes.

As elimination proceeds, the active trailing submatrix shrinks, leading to an uneven distribution of work under a contiguous column-wise partition.

\begin{figure}[!t] \centering \includegraphics[width=3.5in]{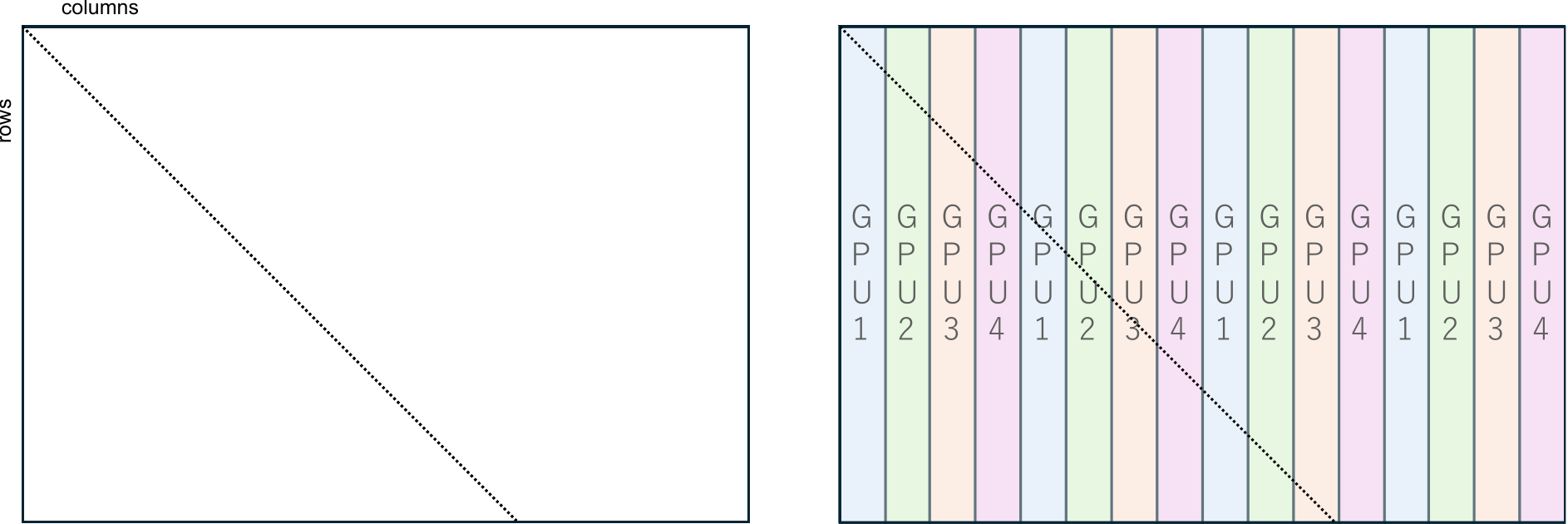}
\caption{A block cyclic distribution of a GF(2) matrix for nullspace calculation. }
\label{fig_nullspace_dist}
\end{figure}

\begin{figure}[!t] \centering \includegraphics[width=3.5in]{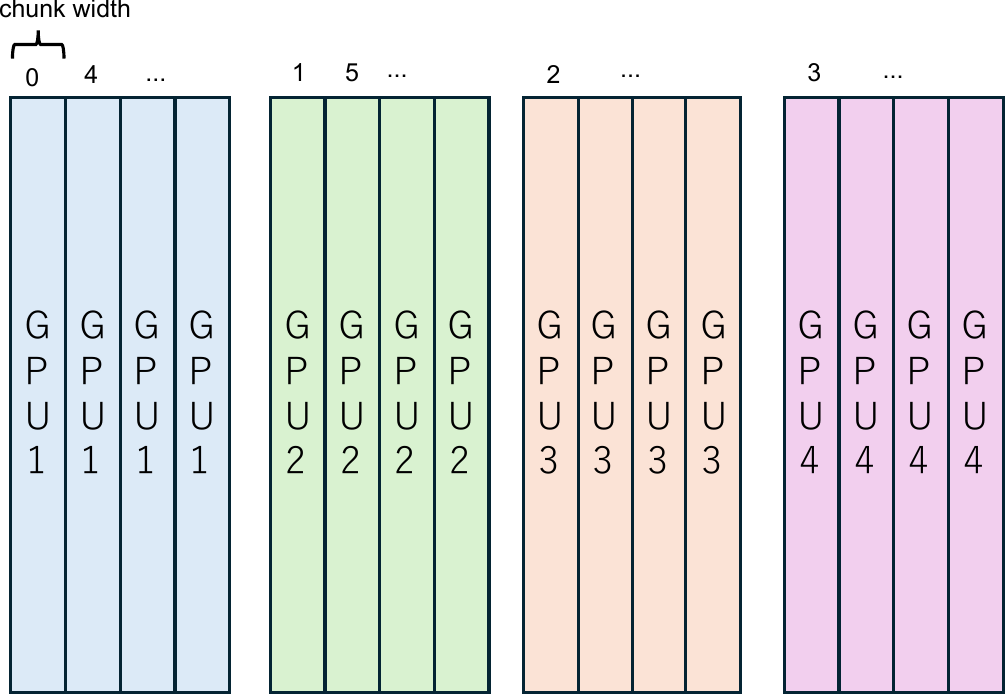}
\caption{GF(2) matrix is divided into chunks and distributed to GPUs and stored as a list of chunks. }
\label{fig_dist_chunks}
\end{figure}

We use a column-wise block-cyclic distribution to balance the workload, as shown in Figs.~\ref{fig_nullspace_dist} and~\ref{fig_dist_chunks}. The bit-packed matrix is divided into chunks, each containing a fixed number of 64-bit column words, and the chunks are assigned cyclically to GPUs. Each GPU stores and updates only its assigned chunks, as shown in the lower middle panel of Fig.~\ref{fig:tohpe-gpu-overview}.

The chunk width is chosen as a power of two near $\lceil m_i/64\rceil/(16G)$ words, giving approximately sixteen chunks per GPU. Larger chunks reduce communication frequency, whereas smaller chunks improve load balance.

Rows are never physically exchanged, neither between GPUs nor inside a GPU. Instead each GPU keeps a row permutation vector, and selecting a pivot row only swaps two entries of that vector. Since the pivot search of every stage is driven by data that is identical on all GPUs, the permutation vector, the list of pivot columns, the current rank and the list of free columns evolve identically on every GPU. This replicated bookkeeping is what allows the solver to communicate matrix data only and never any control information.

\subsubsection{GPU distributed construction of the constraint matrix}
The first stage in Fig.~\ref{fig:tohpe-gpu-overview} constructs the constraint matrix directly in the distributed GPU layout.

Each constraint row is formed from a row of $P$ or the bitwise AND of two rows of $P$. Since all-zero rows impose no constraints, we identify and compact nonzero rows before constructing their distributed representations.

This avoids materializing the full constraint matrix in host memory and transferring it
to the GPUs.

The host first packs $A$ into a bit transposed, row major form in which one word holds 64 consecutive columns of one row of $A$; this transposition is required because $A$ is stored as a list of columns in the rest of the optimizer. The packed $A$ is small enough to be replicated on every GPU. A first kernel then scans all $n + n(n-1)/2$ candidate rows of $L$, tests whether the corresponding AND is nonzero, and writes the flat pair index $a \cdot n + b$ for the surviving rows and a sentinel value for the zero rows, while counting the survivors with a block level reduction and one atomic addition. A stream compaction of that array yields a dense list of pair indices, and a second kernel assigns one thread to each surviving row, recovers the pair $(a, b)$ from its index, and writes the AND of the two rows of $A$ into the words of its own chunks only. Each GPU therefore allocates and fills exactly its own column stripe of $L$. The index list is recomputed redundantly on every GPU rather than being computed once and scattered, which avoids an additional collective. Recomputing the rows of $L$ from a pair of row indices instead of storing them follows the same principle as the candidate regeneration described in Section \ref{subsec:zcandidate}.

\subsubsection{Distributed forward elimination}
The distributed nullspace solver shown in Fig.~\ref{fig:tohpe-gpu-overview} performs forward elimination one column chunk at a time. Before processing a chunk, its owner broadcasts that chunk with NCCL. The owner uses its local copy in place, while every other GPU stores the received chunk as the common reference for pivot selection. All GPUs therefore observe the same focusing columns and independently reproduce the same pivot sequence without exchanging control information.

Pivot selection and row elimination are executed in a single cooperative kernel launch, allowing a grid-wide barrier between the two operations. For each focusing column, every thread scans a strided subset of the remaining rows and reports the first row containing a one. The candidate row indices are reduced to their minimum, first within thread groups and then across the grid using a device-scope atomic minimum. After the barrier, all threads use the selected pivot to eliminate that column from the remaining rows. The grid is split dynamically between the row and word dimensions according to the shape of the remaining submatrix, and the leading partial word is masked so that columns already eliminated to the left of the pivot are not modified.

Each GPU applies the resulting row operations both to the reference chunk and to the locally owned chunks to its right, keeping the distributed trailing submatrix consistent. The rank and the list of free columns remain in device memory across kernel launches, so the host-side loop over chunks does not transfer solver state. Repeating this broadcast-and-eliminate procedure over all chunks produces the distributed row-echelon matrix.

\subsubsection{Distributed RREF generation}
After forward elimination, the distributed matrix is converted to RREF by eliminating entries above each pivot. To reduce communication overhead, pivot rows are processed in batches, as shown in Fig.~\ref{fig:tohpe-gpu-overview}. For each pivot in a batch whose column is local, a collect kernel gathers the column bits above the pivot and transposes them into a packed elimination mask containing one bit per row; warp-shuffle reductions collapse 32 row bits into one 32-bit word.

The masks for the entire batch are exchanged with one NCCL sum allreduce. Because every pivot column has exactly one owner, at most one GPU contributes a nonzero mask for each pivot, and the sum acts as a union. The RREF kernel then reads these masks to determine which rows require each pivot-row update and applies the updates only to locally owned chunks, again splitting the grid dynamically between the row and word dimensions. Consequently, the number of collectives is proportional to the number of batches rather than to the rank of $L$, while the bit-transposed representation communicates only one bit per matrix row and pivot.

\subsubsection{GPU distributed solver}
Finally the third kernel solves and generates a bit vector from the RREF matrix. The RREF defines one nullspace basis vector per free column, and every nonempty subset of these basis vectors gives a candidate $y$ with $Ly = 0$. TOHPE additionally requires the candidate to be usable for the rank one update, which excludes the zero vector and the all ones vector of odd weight; we enumerate the subsets as bit masks over the free columns in increasing order of the mask and take the first candidate that satisfies this condition, which reproduces the search order of the reference implementation. The free columns are shuffled beforehand with a pseudo random permutation seeded from the number of columns, so that all GPUs derive the same enumeration order without communicating.

The condition on a candidate depends only on the number of one bits of $y$, so we never materialize the candidate vectors during the search. To find the solution, we count number of one bits on each free columns and of the pivot bits they induce, evaluating a batch of candidate masks in parallel with one thread block per mask. Each GPU can only count the contributions of the free columns it owns, so we sum counts by using reduce operation of NCCL over the batch, which gives the exact number of one bits of every candidate of the batch on every GPU. The host then scans the batch and selects the first candidate that is neither zero nor an odd weight all ones vector. Only the selected mask is materialized: one kernel accumulates the corresponding free column and pivot bits into a local $y$ buffer with atomic XOR operations, the local buffers are XOR combined over the GPUs of a node and then over the MPI processes with an XOR allreduce. The search therefore costs one collective per batch of candidates plus one final combine, instead of one basis vector construction per candidate.

\subsection{GPU optimized Z candidate selection}
\label{subsec:zcandidate}
The third GPU-accelerated stage in Fig.~\ref{fig:tohpe-gpu-overview} selects the update vector $z$ that maximizes the candidate score defined in Appendix~\ref{app:tohpe-details}.

For a parity table with $m_i$ columns, TOHPE generates candidates from $m_i(m_i-1)/2$ distinct column pairs and $m_i$ individual columns. A pair $(a,b)$ generates the candidate $z=P_{:,a}\oplus P_{:,b}$, whereas a single column generates $z=P_{:,a}$.

Multiple column pairs may produce the same $z$, requiring their score contributions to be accumulated. The main challenge is to enumerate these quadratic candidate generators and aggregate their contributions without exceeding GPU memory capacity.

To reduce memory consumption during candidate aggregation, we use the GPU hash-map implementation provided by NVIDIA cuCollections~\cite{cuCollections}.

Rather than storing an entire $n$-bit candidate vector as a hash-map key, we store a compact 64-bit identifier of its generating column or column pair, together with a 64-bit accumulated score.

For a pair candidate, the identifier is computed as $a m_i+b$. The candidate vector is reconstructed on demand for hashing and equality checks. We use FNV-1a for hashing and compare the reconstructed candidate vectors for equality.

This ensures that hash collisions do not cause distinct candidate vectors to be merged. Each hash-map entry stores 16 bytes of key and score data, independently of the parity-table row count $n$.
For the same bit vectors, we choose the less index; when an insertion finds that the bit vector is already present, we apply an atomic minimum to the stored key and an atomic addition to the stored score. Overwriting the key of an occupied entry is safe here because every key that reaches the same entry generates the same bit vector, so the hash value and the equality of the entry are unchanged. Pairs whose XOR is zero do not represent a candidate, and pairs whose score is zero contribute nothing to an accumulated score; both are discarded before the insertion, which keeps them out of the map entirely and reduces its occupancy.

As illustrated in the lower-right panel of Fig.~\ref{fig:tohpe-gpu-overview}, we assign candidate ownership according to the hash of the candidate vector rather than the indices of the columns that generate it.

For $G$ GPUs, the owner of a candidate $z$ is determined by
\[
    \operatorname{owner}(z)
    = h(z)\bmod G.
\]
This ensures that all generators producing the same candidate vector are assigned to the same GPU, where their score contributions can be aggregated locally.

The column-pair space itself is not partitioned across GPUs. Each GPU independently enumerates all candidate-generating pairs and processes only those whose candidate hash belongs to its assigned partition.

This design avoids inter-GPU communication of candidate vectors or partial scores during aggregation, at the cost of redundant pair enumeration across GPUs.

To fit candidate aggregation within GPU memory, we further divide the candidate space into $N_p$ hash partitions, using $h(z)\bmod N_p$ as the partition identifier.

If a partition cannot be processed within the available GPU memory, we increase the number of partitions and process multiple partitions sequentially on each GPU.

Because partition assignment depends only on $z$, all contributions to the same candidate remain within a single partition. No inter-GPU aggregation is required.

However, each additional partition requires another scan of the full column-pair space, introducing a tradeoff between memory usage and redundant computation.

After a subset is built we find its best entry with two passes over the hash map. The first pass takes the maximum score with an atomic maximum, and the second pass takes the minimum key among the entries whose score is equal to that maximum, so that the selected candidate does not depend on the order in which the threads reach the map. After all subsets are built, we find the best scored bit vector and compare with all the subset to find the best one, and across MPI processes we take a maximum allreduce of the score followed by a minimum allreduce of the index in which the processes that did not reach the maximum substitute a sentinel value. The winning index is finally decoded back into its pair of column indices and the corresponding bit vector is regenerated once for the rank one update of the gate synthesis matrix.

Once the best candidate $z$ is selected, the parity table is updated using the rank-one transformation $P\oplus zy^T$, as shown in Fig.~\ref{fig:tohpe-gpu-overview}.

If $y$ has odd Hamming weight, an additional column $z$ is appended to preserve the signature tensor. Zero columns and duplicate column pairs are then removed, producing the parity table for the next iteration.

\section{Experimental Methodology}
\label{sec:methodology}

\subsection{Platform}

All experiments were conducted on an NVIDIA GB200 NVL72 system \cite{nvidia-gb200-nvl72}. The system comprises 72 Blackwell GPUs interconnected by fifth-generation NVLink within a single NVLink domain. Each compute node contains four GPUs, and our experiments use up to four nodes (16 GPUs).

The NVLink interconnect provides high-bandwidth GPU-to-GPU communication across nodes within the rack, which is relevant to the collective operations required by the distributed GF(2) solver. Table \ref{tab:gb200} summarizes the hardware specifications.

\begin{table}[!t]
\centering
\caption{NVIDIA GB200 specifications \cite{nvidia-gb200-nvl72}. A superchip
is one Grace CPU with two Blackwell GPUs; a compute node is one tray of two
superchips, which is the unit we scale over. Per-node and per-GPU figures are
derived from the rack and superchip figures.}
\label{tab:gb200}
\small
\setlength{\tabcolsep}{4pt}
\begin{tabular}{lrrr}
\toprule
 & Rack & Superchip & Node \\
 & (NVL72) & & (2 superchips) \\
\midrule
Blackwell GPUs          & 72      & 2      & 4 \\
Grace CPUs              & 36      & 1      & 2 \\
Arm Neoverse V2 cores   & 2592    & 72     & 144 \\
GPU memory (HBM3E)      & 13.4 TB & 372 GB & 744 GB \\
GPU memory bandwidth    & 576 TB/s & 16 TB/s & 32 TB/s \\
NVLink bandwidth        & 130 TB/s & 3.6 TB/s & 7.2 TB/s \\
CPU memory (LPDDR5X)    & 17 TB   & ---    & --- \\
CPU memory bandwidth    & 14 TB/s & ---    & --- \\
FP64 dense              & 2880 TFLOPS & 80 TFLOPS & 160 TFLOPS \\
FP32 dense              & 5760 TFLOPS & 160 TFLOPS & 320 TFLOPS \\
\bottomrule
\end{tabular}
\end{table}

\subsection{Software configuration}
\verb|fast_topt| is compiled as C++17 with CUDA separable compilation and
generated for the Blackwell target \verb|sm_100|. Inter-GPU collectives use NCCL,
inter-process communication uses MPI, and the host side uses OpenMP to drive the
GPUs of a node, one host thread per GPU. The GPU hash map of the candidate
selection kernel is \verb|cuco::static_map| from the NVIDIA cuCollections library.
The exact toolchain was CUDA 13.3, NVIDIA HPC SDK 26.5, NCCL 2.32.3.

We use one MPI process per node, with four OpenMP threads controlling the four GPUs.
NCCL is initialized once over all
$N_{\mathrm{dev}} \times N_{\mathrm{proc}}$ GPUs and reused across TOHPE iterations.
The chunk width of the constraint matrix and the number of hash map subsets are
derived from the GPU count as described in Sections \ref{subsec:nullspace} and
\ref{subsec:zcandidate}; no other option varies between runs.

\subsection{Benchmark configurations}
We report two sets of experiments.

The \emph{scaling} experiment measures how the distributed implementation behaves
as GPUs are added. It spans 1, 2 and 4 nodes, that is 4, 8 and 16 GPUs, on a
single input: the $\mathrm{GF}(2^{256})$ multiplier, whose gate synthesis matrix
has 458752 columns and 1279 active rows at a density of 0.134\%, corresponding to
an initial T-count of 458752. We chose this instance because it is the largest
input in our benchmark set, and because it is out of reach for a CPU run: Table
\ref{tab:no-tmerge-four-families} shows the CPU implementation already exceeding a
1200~s budget at $\mathrm{GF}(2^{64})$, two doublings smaller. It is therefore the case where distribution has to carry the whole cost, and the one whose constraint matrix no single GPU can hold comfortably.

The \emph{single-GPU} experiment isolates the effect of circuit structure from the
effect of parallelization. It runs all four circuit families of Appendix
\ref{app:benchmark-circuits} on one GPU, over the range of sizes each family
completes within the batch time limit.

In both sets, TOHPE selects the first feasible $y$ it encounters while enumerating
the nullspace basis of the constraint matrix in a fixed order, and each run
continues until an iteration finds no feasible $y$, which is the algorithm's
natural termination condition rather than a fixed iteration budget.

\subsection{Measurement}
The instrumented build reports, for every iteration, the total iteration time and
the times of the nullspace solver and the candidate selection, together with the
surviving column count; the solver time is further split into host-side packing,
device initialization, forward elimination, RREF generation and the $y$ search.
All times come from the host steady clock on rank~0 around the corresponding
phase. We report per-iteration times as well as totals because the workload
changes substantially as the parity table shrinks, so a single average would hide
the behaviour that determines how the implementation scales.

\section{Results and Analysis}
\label{sec:results}

Using the two benchmark configurations of Section \ref{sec:methodology}, our main
results are the following. On the $\mathrm{GF}(2^{256})$ multiplier, going from 4
to 16 GPUs reduces the mean iteration time by $2.36\times$, with the nullspace
solver reaching $2.56\times$ and the candidate selection $1.78\times$; Table
\ref{tab:gpu-scaling} collects these figures. The limit on further scaling is
forward elimination, which is communication bound by construction and does not
improve at all. Across circuit families on a single GPU, the cost of optimization
varies by more than an order of magnitude at identical initial T-count, and the
cost per removed T gate spans nearly two orders of magnitude, so the T-count alone
does not predict the cost of reducing it. The remainder of this section examines
each of these in turn.

\begin{figure}[!t] \centering \includegraphics[width=3.5in]{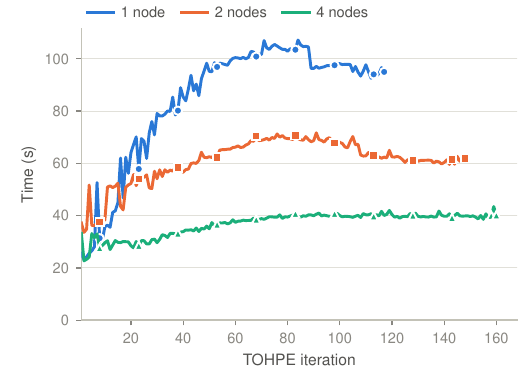}
\caption{Total time per TOHPE iteration on 1 to 4 nodes of the GB200 cluster, on the $\mathrm{GF}(2^{256})$ multiplier. The three runs terminate after a different number of iterations because the $y$ selected in an iteration depends on the data distribution.}
\label{fig_gf2_256_iteration}
\end{figure}

\begin{figure}[!t] \centering \includegraphics[width=3.5in]{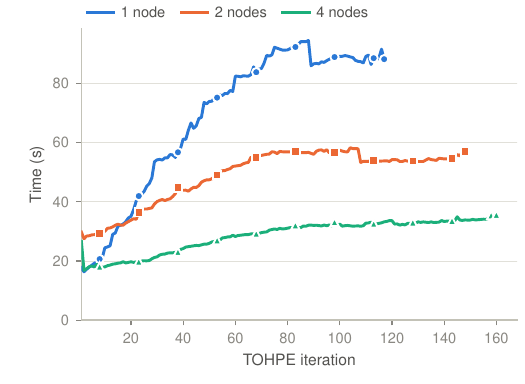}
\caption{Nullspace solver time per TOHPE iteration on 1 to 4 nodes of the GB200 cluster, on the $\mathrm{GF}(2^{256})$ multiplier.}
\label{fig_gf2_256_elimination}
\end{figure}

\begin{figure}[!t] \centering \includegraphics[width=3.5in]{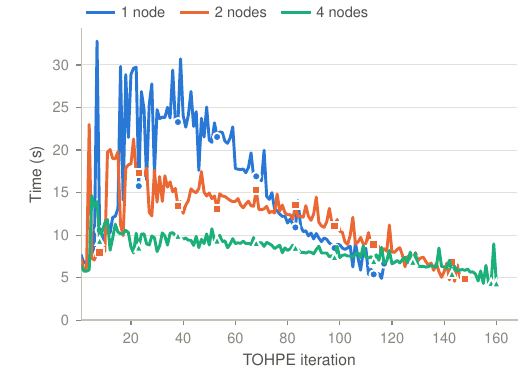}
\caption{Z candidate selection time per TOHPE iteration on 1 to 4 nodes of the GB200 cluster, on the $\mathrm{GF}(2^{256})$ multiplier.}
\label{fig_gf2_256_zcandidate}
\end{figure}

Figures \ref{fig_gf2_256_iteration}, \ref{fig_gf2_256_elimination} and
\ref{fig_gf2_256_zcandidate} report the per-iteration total, nullspace and
candidate selection times for the scaling experiment. The two kernels account for
essentially the whole iteration: averaged over a run, the nullspace solver takes
81.0\%, 80.3\% and 77.3\% of the iteration time and the candidate selection
18.8\%, 19.4\% and 22.3\% on 1, 2 and 4 nodes, leaving under 0.5\% for the
rank-one update and the removal of duplicate columns.

The three runs do not execute the same number of iterations: they terminate after
117, 148 and 160 iterations at final T-counts of 225503, 226391 and 228640, all
close to half of the initial T-count. The reason is that the free columns of the
constraint matrix are distributed over the GPUs, and the order in which the
nullspace basis is enumerated follows that distribution; with a different GPU
count the enumeration reaches a different feasible $y$ first. Each choice is
equally valid, but it leads to a different sequence of rank-one updates, so the
three runs follow different trajectories through the same search space. Total
runtime therefore mixes parallel speedup with trajectory differences, and we base
the scaling discussion on per-iteration times over the 117 iterations common to
all three runs. That comparison is conservative: at iteration 117 the 1-node run
has already reduced the matrix to 225527 columns while the 4-node run still
carries 234575, so the slower configuration is working on the smaller matrix.

\begin{table}[!t]
\centering
\caption{Per-iteration timings of the distributed GPU TOHPE on the
$\mathrm{GF}(2^{256})$ multiplier, averaged over the 117 iterations that all three
runs share. Speedup is relative to the 1-node run; efficiency is the speedup
divided by the GPU count ratio.}
\label{tab:gpu-scaling}
\small
\setlength{\tabcolsep}{4pt}
\begin{tabular}{lrrr}
\toprule
 & 1 node & 2 nodes & 4 nodes \\
 & (4 GPUs) & (8 GPUs) & (16 GPUs) \\
\midrule
Iteration (s)                & 84.45 & 60.73 & 35.80 \\
\quad speedup / efficiency   & 1.00 & 1.39 / 70\% & 2.36 / 59\% \\
Nullspace solver (s)         & 68.42 & 47.43 & 26.73 \\
\quad speedup / efficiency   & 1.00 & 1.44 / 72\% & 2.56 / 64\% \\
\quad forward elimination (s)& 14.08 & 23.40 & 13.40 \\
\quad RREF generation (s)    & 51.61 & 21.26 & 10.61 \\
Z candidate selection (s)    & 15.88 & 13.14 &  8.91 \\
\quad speedup / efficiency   & 1.00 & 1.21 / 60\% & 1.78 / 45\% \\
\midrule
Iterations to termination    & 117 & 148 & 160 \\
Total runtime (s)            & 9975 & 9065 & 5945 \\
Final T-count                & 225503 & 226391 & 228640 \\
\bottomrule
\end{tabular}
\end{table}

\subsection{Scaling of the nullspace solver}
The nullspace solver is the better scaling of the two kernels, reaching a speedup
of 1.44 on 8 GPUs and 2.56 on 16 GPUs, and its two stages behave in opposite
ways. RREF generation drops from 51.61 s to 21.26 s and then to 10.61 s, a
speedup of 2.43 and 4.87, whereas forward elimination stays essentially flat at
14.08 s, 23.40 s and 13.40 s and is in fact slowest on two nodes. Since the
nullspace solver is dominated by RREF generation on one node, the aggregate still
scales, but forward elimination becomes the larger of the two stages on 4 nodes
and therefore bounds any further improvement.

The split follows from how the two stages communicate. Forward elimination
broadcasts one column chunk per step, so the number of steps is the number of
chunks. Because the chunk width is sized to give every GPU a fixed number of
chunks, it halves whenever the GPU count doubles (128, 64 and 32 words in the
first iteration of the three runs), and the step count doubles exactly as the
volume per step halves. The total volume each GPU receives is thus
$\lceil m_i/64 \rceil \times \mathit{nrows}$ words --- the whole constraint matrix
bar its own chunks --- regardless of $P$, while the arithmetic per GPU falls as
$1/P$. Adding GPUs therefore removes work that was never the bottleneck and
doubles the number of latency-exposed steps, which is why this stage cannot scale.

The 8-GPU configuration is slower still, at 23.40~s against 14.08~s on 4 GPUs,
and the per-step cost explains why: 125.7~ms, 104.5~ms and 29.9~ms per broadcast
step at 4, 8 and 16 GPUs. Going from 4 to 8 GPUs doubles the step count while
reducing the per-step cost by only 17\%, because the 4-GPU run communicates
entirely within one node whereas the 8-GPU run crosses the node boundary for the
first time, and the smaller messages do not yet amortize that. At 16 GPUs the
messages are small enough that the per-step cost falls by a further $3.5\times$,
which more than compensates for the doubled step count. The 8-GPU point is thus
the crossover where the inter-node transition has been paid but the message size
has not yet dropped far enough to repay it.

RREF generation scales for the complementary reason: its collectives are batched,
so the volume exchanged per batch is small relative to the elimination work it
enables, and that work is partitioned. Its measured speedup exceeds the GPU count
ratio, which should be read together with the trajectory caveat above rather than
as a genuine super-linear effect, since the matrix at a given iteration index is
not the same matrix in the three runs.

\subsection{Scaling of the Z candidate selection}
Candidate selection is the weaker scaling kernel, with a speedup of 1.21 on 8 GPUs
and 1.78 on 16 GPUs, an efficiency of 45\% at 16 GPUs. This is the expected
consequence of the decomposition of Section \ref{subsec:zcandidate}, where the
subsets partition the candidates rather than the pairs: every subset scans the
whole $O(m_i^2)$ pair space and inserts only what it owns. Adding GPUs therefore
divides the hash map insertions, the map occupancy and the final reduction, but
leaves the pair scan replicated. Only the memory-bound part of the kernel scales,
which is why the speedup is well above one but far from the GPU count ratio.
Partitioning the pair space as well, while keeping all contributions to one bit
vector in one place, would require a second pass or an exchange of partial scores,
and is the main opportunity we see for improving this kernel.

\subsection{Behavior across iterations}
The two kernels also move in opposite directions as the optimization proceeds,
which is the most visible feature of Figures \ref{fig_gf2_256_elimination} and
\ref{fig_gf2_256_zcandidate}. Comparing the first twenty and the last twenty
iterations of each run, the nullspace solver grows by a factor of 3.54, 1.79 and
1.79 while candidate selection shrinks by a factor of 2.01, 2.14 and 1.73.
Candidate selection follows the column count, which falls from
458752 to roughly 225000 in the first few iterations and then decreases slowly, so
the pair space it scans shrinks with it. The nullspace solver instead becomes more
expensive even though the matrix becomes smaller, because the rank one updates
densify the matrix: more row pairs produce a nonzero row of $L$, and the
elimination produces more fill-in, so more rows have to be updated per pivot. The
growth is concentrated in RREF generation, which on one node rises from 2.90 s in
the first iteration to 64.88 s at iteration 117, a factor of more than twenty,
while the column count falls by half over the same interval. Distribution
mitigates this growth substantially: over the same 117 iterations the same
quantity rises only from 1.46 s to 15.50 s on 4 nodes, and the peak iteration time
falls from 107.2 s on one node to 43.5 s on four, so the configurations differ far more at the end of a run than at its
beginning.

\subsection{Behavior across circuit families}
\begin{figure}[!t] \centering \includegraphics[width=3.5in]{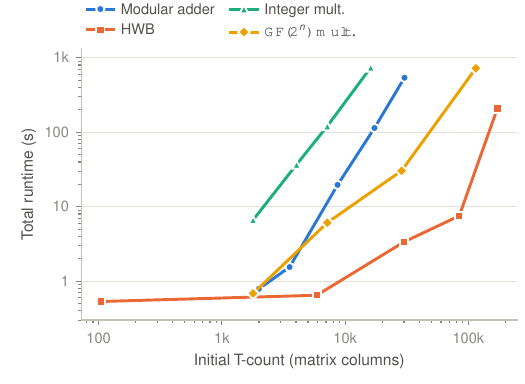}
\caption{TOHPE total runtime on one GB200 GPU against the initial T-count, for the four circuit families. Both axes are logarithmic.}
\label{fig_1gpu_time}
\end{figure}

\begin{figure}[!t] \centering \includegraphics[width=3.5in]{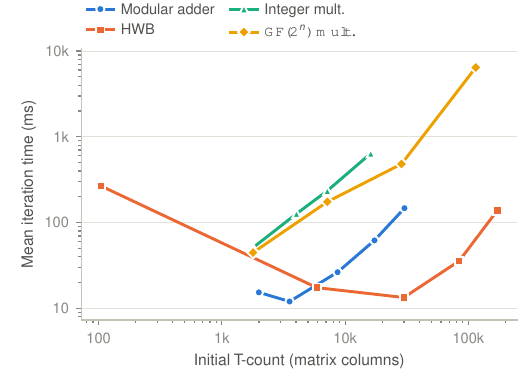}
\caption{Mean TOHPE iteration time on one GB200 GPU against the initial T-count. The leftmost point of the HWB series is the $n=6$ run, which completes in two iterations and is therefore dominated by the one-time GPU initialization.}
\label{fig_1gpu_meaniter}
\end{figure}

Table \ref{tab:tohpe-gpu-1gpu} lists the single-GPU runs, and Figures
\ref{fig_1gpu_time} and \ref{fig_1gpu_meaniter} plot their total runtime and mean
iteration time against the initial T-count, which for these inputs is also the
number of columns of the gate synthesis matrix. Both use logarithmic axes, since
problem size and measured times each span about four decades. The two runs that
hit the scheduler time limit (modular adder and integer multiplier, both at
$n=32$) are absent from the figures because they have no total runtime.

The clearest result is that the initial T-count does not predict the cost of
optimization. Two sizes appear in two families at once, and in both cases the two
families behave very differently. At an initial T-count of 7168 the integer
multiplier at $n=16$ takes 120.8~s over 513 iterations, while the
$\mathrm{GF}(2^{32})$ multiplier takes 6.1~s over 34 iterations --- a factor of 20
in runtime, and 16 in runtime per removed T gate, for inputs of identical T-count
that remove a comparable number of gates (4605 against 3725). The same pair at
1792 differs by a factor of 10 in runtime and 8 per removed T gate, so the gap
widens with size. What separates them is the width of the gate synthesis matrix:
2127 active rows against 95. Since the constraint matrix has
$O(\text{rows}^2)$ rows, the row count rather than the column count sets the cost
of an iteration, and two circuits with the same T-count can sit an order of
magnitude apart.

The reduction achieved also varies sharply by family, which matters when reading
the runtimes. HWB is reduced almost completely --- $n=12$ goes from 171465 to 208
T gates --- and the modular adder to a few percent of its input, whereas the
$\mathrm{GF}(2^n)$ multiplier only halves (114688 to 58068) and the integer
multiplier reaches about a third. A family that keeps finding productive rank-one
updates therefore runs for many more iterations.

Total runtime (Figure \ref{fig_1gpu_time}) grows faster than the problem size in
every family. Fitting a power law over the measured range gives exponents of 2.48
for the modular adder, 2.14 for the integer multiplier, 1.62 for the
$\mathrm{GF}(2^n)$ multiplier and 1.52 for HWB, the last excluding its $n=6$
point. Mean iteration time (Figure \ref{fig_1gpu_meaniter}) accounts for only part
of that growth, with exponents of 1.15 for both the integer multiplier and the
$\mathrm{GF}(2^n)$ multiplier, 0.87 for the modular adder and 0.57 for HWB. Note
that the ordering differs between the two figures: the modular adder has the
steepest total runtime but the second shallowest iteration time, so almost all of
its growth comes from the iteration count rather than from the cost of an
iteration. At their largest completed sizes it needs 3652 iterations, against 1491
for HWB, 1153 for the integer multiplier and only 111 for the $\mathrm{GF}(2^n)$
multiplier. This is the mechanism behind the comparison above: the integer
multiplier pays a high price per iteration, while the modular adder pays a
moderate price a great many times.

The two families also differ in how much each iteration accomplishes. At the
largest completed size the $\mathrm{GF}(2^n)$ multiplier removes 510 columns per
iteration, against 115 for HWB and under 10 for both the modular adder and the
integer multiplier. Dividing runtime by the number of removed T gates, HWB is the
cheapest family at 1.2~ms per gate, the $\mathrm{GF}(2^n)$ multiplier follows at
12.7~ms, the modular adder at 19.3~ms and the integer multiplier is the most
expensive at 71.5~ms --- a spread of nearly two orders of magnitude, even though
their mean iteration times lie within a factor of 50.

\section{Conclusion}

We presented a distributed multi-GPU implementation of TOHPE for large parity tables. The implementation maps the two dominant kernels to different parallelization strategies: the $\mathrm{GF}(2)$ solver distributes matrix chunks and communicates pivot-dependent data, whereas candidate selection distributes hash ownership and regenerates candidate vectors instead of exchanging or storing them. Direct construction of the constraint matrix in its distributed layout, batched bit-packed collectives for RREF generation, and memory-bounded hash subsets allow the optimization to remain on the GPUs throughout an iteration.

On the $\mathrm{GF}(2^{256})$ multiplier with an initial T-count of 458752, increasing the configuration from 4 to 16 GB200 GPUs reduced the mean time over the 117 iterations common to all runs from 84.45~s to 35.80~s. This $2.36\times$ speedup is composed of $2.56\times$ in the nullspace solver and $1.78\times$ speedup in candidate selection. These values are not a trajectory-independent strong-scaling measurement: changing the data distribution changes the selected nullspace vectors, so the configurations follow different optimization paths. Nevertheless, the common-iteration comparison is conservative for this experiment because the 16-GPU run processes a larger parity table at iteration 117 than the 4-GPU run. The single-GPU circuit-family experiments further show that optimization cost is not determined by the initial T-count. The number of rows of the parity table sets the cost of an iteration, and circuit structure sets how many iterations are needed.

The results identify the remaining bottlenecks rather than demonstrate ideal scaling. Forward elimination communicates approximately the full distributed constraint matrix per GPU while exposing more communication steps as the chunk width decreases, and candidate selection repeats the complete quadratic pair scan for every hash subset. Further scaling therefore requires changing these decompositions, for example by reducing pivot-exchange frequency and partitioning pair enumeration while combining partial scores. A distribution-independent rule for selecting $y$ is also needed for controlled strong-scaling comparisons. Finally, the multi-GPU evaluation covers one circuit family and one large instance; establishing general performance claims will require multi-GPU measurements across circuit families and sizes.

\appendix
\setcounter{equation}{0}
\numberwithin{equation}{section}
\section{Benchmark Circuit Families}
\label{app:benchmark-circuits}

We use four scalable families of reversible circuits.  In all cases, the size
parameter $n$ denotes the width of the data or operand registers, rather than
the total number of qubits after circuit decomposition and preprocessing.

\paragraph{Cuccaro ripple-carry adder.}
The Cuccaro circuit adds two unsigned $n$-bit integers while preserving the
first operand.  Its action on the computational basis is
\begin{equation}
  \lvert a\rangle\lvert b\rangle\lvert 0\rangle_{\mathrm{cin}}
  \lvert 0\rangle_z
  \longmapsto
  \lvert a\rangle
  \lvert (a+b)\bmod 2^n\rangle
  \lvert 0\rangle_{\mathrm{cin}}
  \lvert \lfloor(a+b)/2^n\rfloor\rangle_z .
\end{equation}
The implementation consists of a forward chain of majority (MAJ) gates, the
extraction of the final carry into $z$, and a reverse chain of unmajority-and-add
(UMA) gates.  It uses $2n+2$ source-circuit qubits and has circuit size linear
in $n$, making it the regular, linearly scaling arithmetic family in our tests.

\paragraph{Hidden-weighted-bit permutation.}
For an $n$-bit string $x$, let $w=\operatorname{wt}(x)$ denote its Hamming
weight.  The reversible HWB circuit used here cyclically shifts the data by its
own weight:
\begin{equation}
  y_i=x_{(i-w)\bmod n}, \qquad i=0,\ldots,n-1.
\end{equation}
Thus, the bit initially at position $j$ moves to position $(j+w)\bmod n$.
The circuit first computes $w$ into a
$\lceil\log_2(n+1)\rceil$-qubit work register, applies weight-controlled cyclic
rotations, and then uncomputes the weight register.  The work register is
therefore returned to zero.  This construction contains multi-controlled
operations and provides a less regular optimization workload than the Cuccaro
adder.

\paragraph{Integer multiplier.}
The integer-multiplier family implements an unsigned $n$-by-$n$-bit
schoolbook multiplication,
\begin{equation}
  \lvert a\rangle\lvert b\rangle\lvert 0\rangle_{p}
  \longmapsto
  \lvert a\rangle\lvert b\rangle\lvert ab\rangle_{p},
\end{equation}
where $p$ is a $2n$-bit product register.  For each multiplier bit, the circuit
computes a partial product, adds it to the appropriate shifted window of $p$
using a Cuccaro ripple-carry adder, and uncomputes the temporary partial-product
register. Our implementation uses $5n+1$ source-circuit qubits; all
work qubits are returned to zero.  Its non-Clifford gate count grows
quadratically with $n$.

\paragraph{$\mathrm{GF}(2^n)$ multiplier.}
This family multiplies two elements of the binary extension field
$\mathrm{GF}(2^n)$.  Elements are represented in a polynomial basis, and the
product is reduced modulo the fixed irreducible polynomial associated with each
benchmark instance.  The reversible action is
\begin{equation}
  \lvert a\rangle\lvert b\rangle\lvert 0\rangle_c
  \longmapsto
  \lvert a\rangle\lvert b\rangle
  \lvert a b \bmod f_n\rangle_c ,
\end{equation}
where $a$, $b$, and $c$ are $n$-qubit registers and $f_n$ is the selected
degree-$n$ irreducible polynomial.  Unlike integer multiplication, addition in
$\mathrm{GF}(2^n)$ is bitwise XOR and produces no carry.  The schoolbook construction used in our benchmark has quadratic non-Clifford scaling, but its algebraic structure differs
substantially from that of the carry-based integer multiplier.

Before applying TOHPE, each reversible source circuit is decomposed into Clifford+\(T\) operations and transformed into the phase-polynomial/gate-synthesis representation on which TOHPE operates.

\section{Overview of the TOHPE Algorithm}
\label{app:tohpe-details}

This section gives the algebraic details of TOHPE in Section~\ref{sec:background}. We follow the phase-polynomial and
signature-tensor formulation of algebraic $T$-count optimization
\cite{heyfron2019efficient,vandaele2025lower}.

\subsection{Phase-polynomial and signature-tensor representation}
A Hadamard-free circuit over $\{\mathrm{CNOT},S,T\}$ acts on computational-basis
states as
\begin{equation}
  |x\rangle
  \longmapsto
  \omega^{f(x)}|g(x)\rangle,
  \qquad
  \omega=e^{i\pi/4},
\end{equation}
where
$g:\mathbb{F}_2^n\rightarrow\mathbb{F}_2^n$ is a linear transformation generated by $\mathrm{CNOT}$ gates and $f$ describes the diagonal phase.
The phase function can be expressed as
\begin{equation}
  f(x)
  =
  \sum_{j=1}^{m}
  a_j\left(p_j^T x\bmod2\right)
  \pmod 8,
  \qquad
  p_j\in\mathbb{F}_2^n\setminus\{0\},
  \quad
  a_j\in\mathbb{Z}_8.
  \label{eq:app-phase-polynomial}
\end{equation}

Terms with odd $a_j$ require one $T$-type operation, whereas terms with even $a_j$ are Clifford. Collecting the parity vectors with odd coefficients gives the parity table
\begin{equation}
  P=
  \begin{bmatrix}
    p_1&p_2&\cdots&p_m
  \end{bmatrix}
  \in\mathbb{F}_2^{n\times m}.
  \label{eq:app-parity-table}
\end{equation}
Thus, the number of columns of $P$ is the represented $T$-count.

Using the identity
$x\oplus y=x+y-2xy$~\cite{selinger2013quantum}, each parity function in
Eq.~\eqref{eq:app-phase-polynomial} can be expanded modulo eight as a weighted
polynomial of degree at most three. The coefficients' parity is summarized by the third-order symmetric signature tensor
\begin{equation}
  \mathcal{A}_{\alpha\beta\gamma}
  =
  \left|
    P_{\alpha}\wedge
    P_{\beta}\wedge
    P_{\gamma}
  \right|
  \bmod2
  =
  \sum_{j=1}^{m}
  P_{\alpha j}P_{\beta j}P_{\gamma j}
  \bmod2,
  \label{eq:app-signature}
\end{equation}
where $P_{\alpha}$ denotes the $\alpha$-th row of $P$, $\wedge$ denotes
bitwise AND, and $|\cdot|$ denotes Hamming weight. Equivalently,
\begin{equation}
  \mathcal{A}
  =
  \sum_{j=1}^{m}p_j^{\otimes3}.
\end{equation}

Two parity tables that induce the same signature tensor represent the same
non-Clifford phase. Therefore, $T$-count optimization can be viewed as shortening this rank-one decomposition while preserving $\mathcal{A}$. Zero columns and duplicate column pairs can be removed from the parity table.

\subsection{Rank-one transformations and nullspace constraints}

TOHPE transforms the parity table using
\begin{equation}
  P' = P\oplus zy^T,
  \qquad
  z\in\mathbb{F}_2^n,
  \quad
  y\in\mathbb{F}_2^m.
  \label{eq:app-rank-one-update}
\end{equation}
The vector $z$ is XORed into every column $P_{:,j}$ for which $y_j=1$.

For an even-weight $y$, the transformation preserves the signature tensor when
\begin{equation}
  |P_{\alpha}\wedge y|
  \equiv0\pmod2,
  \qquad
  |P_{\alpha}\wedge P_{\beta}\wedge y|
  \equiv0\pmod2
  \label{eq:app-preservation}
\end{equation}
for all $\alpha<\beta$. These constraints are linear in $y$ over
$\mathbb{F}_2$. Define the binary matrix
\begin{equation}
  L_{(\alpha,\beta),:}
  =
  P_{\alpha}\wedge P_{\beta},
  \qquad
  0\leq\alpha\leq\beta<n.
  \label{eq:app-L}
\end{equation}
Because $P_\alpha \wedge P_\alpha = P_\alpha$, rows with $\alpha=\beta$ impose the constraints $|P_\alpha \wedge y| = 0$, whereas rows with $\alpha<\beta$ impose $|P_\alpha \wedge P_\beta \wedge y| = 0$, all modulo two. The conditions in Eq.~\eqref{eq:app-preservation} can therefore
be imposed through
\begin{equation}
  Ly=0.
  \label{eq:app-nullspace}
\end{equation}

If $|y|$ is even, Eq.~\eqref{eq:app-rank-one-update} can be applied directly. On the other hand, if $|y|$ is odd, TOHPE appends an additional column $z$ after the update:
\begin{equation}
  P'
  =
  \begin{bmatrix}
    P\oplus zy^T & z
  \end{bmatrix}.
  \label{eq:app-odd-correction}
\end{equation}
This is equivalent to extending $y$ by one nonzero entry and restores the
even-weight condition needed for signature preservation.

At each iteration, TOHPE selects a nonzero nullspace vector satisfying
\begin{equation}
  Ly=0,
  \qquad
  y\neq\mathbf{0},
  \qquad
  y\neq\mathbf{1}
  \ \text{or}
  |y|\equiv0\pmod2.
  \label{eq:app-y-condition}
\end{equation}

\subsection{Candidate generation and scoring}

For a selected admissible vector $y$, TOHPE searches for an update vector $z$
that creates removable duplicate or zero columns. The candidate set is
\begin{equation}
  Z
  =
  \left\{
    P_{:,i}\oplus P_{:,j}
    \mid
    0\leq i<j<m
  \right\}
  \cup
  \left\{
    P_{:,i}
    \mid
    0\leq i<m
  \right\}.
  \label{eq:app-candidates}
\end{equation}

For a pair candidate
\begin{equation}
  z=P_{:,i}\oplus P_{:,j},
\end{equation}
columns $i$ and $j$ become identical after the rank-one update whenever
$y_i\oplus y_j=1$. Likewise, for a singleton candidate
\begin{equation}
  z=P_{:,i},
\end{equation}
column $i$ becomes zero when $y_i=1$.

Multiple column pairs can generate the same candidate $z$, so their score
contributions must be aggregated. Define
\begin{equation}
  S(z)
  =
  \left\{
    \{i,j\}
    \mid
    i<j,\;
    P_{:,i}\oplus P_{:,j}=z
  \right\}
  \cup
  \left\{
    \{i,i\}
    \mid
    P_{:,i}=z
  \right\}.
  \label{eq:app-candidate-class}
\end{equation}
The score assigned to a candidate is
\begin{equation}
  s(z;y)
  =
  -\left(|y|\bmod2\right)
  +
  \sum_{\{i,j\}\in S(z)}
  \begin{cases}
    2(y_i\oplus y_j),
    & i\neq j,\\[4pt]
    y_i
    +
    2(y_i\oplus1)
    \left(|y|\bmod2\right),
    & i=j.
  \end{cases}
  \label{eq:app-score}
\end{equation}
The leading negative term accounts for the extra column introduced by
Eq.~\eqref{eq:app-odd-correction} when $|y|$ is odd, while the remaining terms
count the columns made removable by the transformation.

At each iteration, TOHPE applies the rank-one transformation associated with the best candidate, adds a correction column if needed, and removes zero or duplicate columns. The updated parity table is then used in the next iteration. Since each successful step removes at least one column, the procedure terminates after at most \(m\) iterations for a table with \(m\) columns.

\begin{table*}[p]
\centering
\scriptsize
\setlength{\tabcolsep}{3.2pt}
\renewcommand{\arraystretch}{0.94}

\begin{tabular}{llrrrrrrrrrl}
\toprule
Family & $n$ & Rows & $T_{\rm in}$ & $T_{\rm out}$ & $\Delta T$
& Iter. & Time (s) & Mean iter. (ms) & Mean nullspace (ms)
& Mean candidate enumeration (ms) & Status \\
\midrule
Modular adder ($\bmod\,2^n$)
        & 2  & 4  & 7    & 7   & 0    & 0    & 0.001   & --      & --     & --      & OK \\
        & 3  & 7  & 35   & 11  & 24   & 3    & 0.001   & 0.252   & 0.187  & 0.018   & OK \\
        & 4  & 10 & 98   & 31  & 67   & 2    & 0.001   & 0.423   & 0.278  & 0.071   & OK \\
        & 6  & 16 & 385  & 61  & 324  & 9    & 0.006   & 0.694   & 0.166  & 0.407   & OK \\
        & 8  & 22 & 980  & 125 & 855  & 21   & 0.056   & 2.638   & 0.341  & 2.057   & OK \\
        & 10 & 28 & 1995 & 225 & 1770 & 60   & 0.979   & 16.187  & 6.280  & 9.401   & OK \\
        & 12 & 34 & 3542 & 477 & 3065 & 155  & 9.748   & 62.676  & 22.256 & 39.461  & OK \\
        & 16 & 46 & 8680 & 993 & 7687 & 1078 & 373.593 & 346.381 & 69.530 & 273.687 & OK \\
        & 20 & -- & --   & --  & --   & --   & 1200    & --      & --     & --      & TO$^{\dagger}$ \\
\midrule
HWB (Feynman)
        & 6  & 7  & 105    & 21  & 84     & 3    & 0.001   & 0.346   & 0.239 & 0.049   & OK \\
        & 8  & 12 & 5887   & 71  & 5816   & 34   & 0.106   & 3.089   & 0.216 & 2.538   & OK \\
        & 10 & 16 & 29939  & 135 & 29804  & 209  & 7.877   & 37.602  & 0.804 & 35.299  & OK \\
        & 11 & 15 & 84196  & 115 & 84081  & 155  & 7.341   & 47.242  & 0.956 & 44.484  & OK \\
        & 12 & 20 & 171465 & 209 & 171256 & 1028 & 642.683 & 624.825 & 4.310 & 613.699 & OK \\
\midrule
Integer multiplier
        & 4  & 147  & 448  & 163  & 285  & 33  & 0.554   & 16.460  & 9.264   & 4.689   & OK \\
        & 6  & 317  & 1008 & 363  & 645  & 73  & 4.816   & 65.433  & 30.902  & 21.127  & OK \\
        & 8  & 551  & 1792 & 645  & 1147 & 131 & 24.901  & 189.277 & 69.552  & 73.859  & OK \\
        & 12 & 1211 & 4032 & 1443 & 2589 & 295 & 282.832 & 957.127 & 262.714 & 402.184 & OK \\
        & 16 & --   & --   & --   & --   & --  & 1200    & --      & --      & --      & TO$^{\dagger}$ \\
        & 24 & --   & --   & --   & --   & --  & 1200    & --      & --      & --      & TO$^{\dagger}$ \\
\midrule
$\mathrm{GF}(2^n)$ multiplier
        & 4 & 11 & 112 & 41 & 71 & 4 & 0.002 & 0.579 & 0.382 & 0.103 & OK \\
        & 8 & 23 & 448 & 185 & 263 & 8 & 0.014 & 1.681 & 0.360 & 1.063 & OK \\
        & 16 & 47 & 1792 & 839 & 953 & 10 & 0.345 & 33.795 & 3.952 & 28.453 & OK \\
        & 32 & 95 & 7168 & 3553 & 3615 & 20 & 113.895 & 5685.390 & 91.566 & 5578.011 & OK \\
        & 64 & 191 & 28672 & -- & -- & 15 & 1200 & 79768.660 & 1527.616 & 77939.227 & TO$^{\dagger}$ \\
        & 128 & 383 & 114688 & -- & -- & -- & -- & -- & -- & -- & TO$^{\dagger}$ \\
\bottomrule
\end{tabular}
\caption{CPU benchmark results for TOHPE on four circuit families. Runtime is TOHPE execution time; per-iteration values are
    means over completed iterations. Experiments were conducted on a MacBook Pro with an Apple M4 Max processor (16 CPU cores: 12 performance and 4 efficiency cores) and 64 GB unified memory, running macOS 26.6.2 (arm64).}
\label{tab:no-tmerge-four-families}
\end{table*}

\begin{table*}[p]
\centering
\scriptsize
\setlength{\tabcolsep}{3.2pt}
\renewcommand{\arraystretch}{0.94}

\begin{tabular}{llrrrrrrrrrl}
\toprule
Family & $n$ & Rows & $T_{\rm in}$ & $T_{\rm out}$ & $\Delta T$
& Iter. & Time (s) & Mean iter. (ms) & Mean nullspace (ms)
& Mean candidate enumeration (ms) & Status \\
\midrule
Modular adder ($\bmod\,2^n$)
        & 10  & 28   & 1995   & 223   & 1772   & 51   & 0.788   & 15.377   & 14.067   & 1.090    & OK \\
        & 12  & 34   & 3542   & 451   & 3091   & 128  & 1.550   & 12.036   & 10.806   & 0.975    & OK \\
        & 16  & 46   & 8680   & 1034  & 7646   & 740  & 19.646  & 26.432   & 23.135   & 2.625    & OK \\
        & 20  & 58   & 17290  & 1651  & 15639  & 1831 & 113.979 & 62.079   & 53.968   & 6.894    & OK \\
        & 24  & 70   & 30268  & 2412  & 27856  & 3652 & 538.964 & 147.328  & 127.232  & 17.706   & OK \\
        & 32  & 94   & 72912  & --    & --     & 9201 & --      & 317.052  & 220.110  & 92.041   & TO$^{\dagger}$ \\
\midrule
HWB (Feynman)
        & 6   & 7    & 105    & 25    & 80     & 2    & 0.534   & 266.697  & 258.239  & 8.256    & OK \\
        & 8   & 12   & 5887   & 75    & 5812   & 37   & 0.648   & 17.465   & 15.882   & 1.378    & OK \\
        & 10  & 16   & 29939  & 129   & 29810  & 249  & 3.363   & 13.399   & 9.279    & 3.540    & OK \\
        & 11  & 15   & 84196  & 119   & 84077  & 210  & 7.542   & 35.788   & 24.204   & 10.587   & OK \\
        & 12  & 20   & 171465 & 208   & 171257 & 1491 & 207.485 & 138.818  & 67.809   & 68.202   & OK \\
\midrule
Integer multiplier
        & 8   & 551  & 1792   & 643   & 1149   & 129  & 6.637   & 51.108   & 49.274   & 1.376    & OK \\
        & 12  & 1211 & 4032   & 1443  & 2589   & 289  & 36.837  & 126.985  & 123.188  & 2.805    & OK \\
        & 16  & 2127 & 7168   & 2563  & 4605   & 513  & 120.799 & 234.903  & 226.630  & 6.418    & OK \\
        & 24  & 4727 & 16128  & 5763  & 10365  & 1153 & 740.719 & 641.497  & 608.243  & 26.898   & OK \\
        & 32  & 8351 & 28672  & 10281 & 18391  & 2024  & 3840.050 & 1894.393 & 1779.292 & 78.827 & OK \\
\midrule
$\mathrm{GF}(2^n)$ multiplier
        & 16  & 47   & 1792   & 837   & 955    & 15   & 0.685   & 44.785   & 43.381   & 1.203    & OK \\
        & 32  & 95   & 7168   & 3443  & 3725   & 34   & 6.110   & 174.822  & 167.187  & 6.186    & OK \\
        & 64  & 191  & 28672  & 14288 & 14384  & 62   & 30.362  & 482.375  & 388.720  & 89.776   & OK \\
        & 128 & 383  & 114688 & 58068 & 56620  & 111  & 721.119 & 6434.243 & 4786.478 & 1616.961 & OK \\
\bottomrule
\end{tabular}
\caption{Single-GPU benchmark results for the distributed GPU TOHPE on the same
    four circuit families, using one Blackwell GPU of an NVIDIA GB200 NVL72 node.
    Columns are as in Table \ref{tab:no-tmerge-four-families}: runtime is TOHPE execution
    time and per-iteration values are means over completed iterations. The mean
    nullspace column covers the whole solver, that is the on-GPU construction of
    the constraint matrix together with the elimination, the RREF and the $y$
    search. The first iteration of every run additionally pays a one-time GPU
    initialization of roughly 0.5~s, which is why the short runs (HWB $n=6$, with
    two iterations) show a large mean iteration time.
    $^{\dagger}$The modular adder at $n=48$  did not terminate: their batch jobs were cancelled at the
    scheduler time limit, the modular adder at $n=32$ after 9201 completed
    iterations (0.81~h of TOHPE execution) and the integer multiplier at $n=32$
    after 1361 iterations (0.75~h). For these, $T_{\rm out}$ and the total runtime
    are unknown while the per-iteration means are over the iterations that did
    complete.}
\label{tab:tohpe-gpu-1gpu}
\end{table*}

\bibliographystyle{ACM-Reference-Format}
\bibliography{main}

\newpage

\end{document}